# Interfacial Solvation as an Information Channel: An Information-Theoretic Framework for Surface State Inference

*Myongin Oh*[1*], *Changin Oh*[2]

[1]Department of Chemistry, Faculty of Science, Memorial University of Newfoundland, 45 Arctic Ave, St. John's, NL, Canada A1C 5S7

[2]Department of Mathematics, Faculty of Science, Toronto Metropolitan University, 350 Victoria St, Toronto, ON, Canada M5B 2K3

Email: myongino@mun.ca

KEYWORDS. Interfacial solvation; Information theory; Molecular dynamics; Mutual information; Bayesian inference; Solvent orientation; Surface characterization; Surface charge

# ABSTRACT

Interfacial solvent structure reflects the physicochemical properties of a surface, but the amount of information carried by this response and the reliability with which the underlying surface state can be inferred have not been formulated within a unified probabilistic framework. Here, we treat interfacial solvation as an information channel and a Bayesian inverse problem. Using all-atom molecular dynamics simulations of positively and negatively charged graphene in six solvents, we develop an information-theoretic framework for inferring surface charge sign from solvent orientation. After coarse-graining the molecular orientation into an up/down variable, we represent the surface-to-solvent mapping as a binary asymmetric channel, quantify information transmission by mutual information, and recover the surface state by maximum a posteriori decoding. We find that mutual information increases with surface charge density magnitude for all solvents but varies significantly with solvent identity, ranging from 0.301 bits for water to 0.845 bits for dimethyl sulfoxide at 0.20 $C/m^2$. Interestingly, solvent rankings change with charge density and cannot be explained by molecular dipole moment alone. Also, binary coarse-graining retains 77-98% of the surface charge sign information in the original orientational distributions at the highest charge density. Moreover, observations from multiple interfacial molecules progressively reduce the decoding error.

# 1. INTRODUCTION

Solvent molecules in contact with a surface are often characterized by structural and dynamical properties that differ substantially from those in the bulk[1-3]. Such anomalous behavior arises from their direct interactions with the surface and therefore depends on its physicochemical properties. Surface charge provides a particularly clear example of this. The electric field emanating from a charged surface, such as graphene[4-7], silica[8-11], proteins[12-16], and membranes[17-21], perturbs the balance among surface-solvent, ion-solvent, and solvent-solvent interactions, thereby reorganizing the solvent molecules at the interface. Consequently, the interfacial structure encodes, at least in part, information about surface charge. Since the response to this perturbation depends on the molecular characteristics of the solvent, including its polarity and geometry, as well as on its intermolecular interactions, different solvents may carry different amounts of information about the same surface charge state.

This dependence of interfacial solvent structure on surface properties naturally raises an inverse question: can an unknown surface property be inferred from the molecular behavior of the surrounding solvent? Several experimental and computational studies suggest that this is possible. For example, changes in the orientation of interfacial water have been used to probe membrane potential and ion flux in active neurons through nonlinear optical measurements[22]. Computational studies have likewise shown that structural features of interfacial water can be used to predict surface properties such as hydrophobicity[23-24]. These findings suggest that interfacial solvent structure carries an imprint of surface properties that may otherwise be difficult to characterize directly.

Despite these advances, the relationship between solvent response and the information it carries about the surface property of interest has not yet been formulated within a unified probabilistic framework. Previous studies have shown that interfacial solvent structure can be predictive of surface properties[4, 13, 23-24]. Predictive performance alone, however, does not quantify how strongly an observable is statistically linked to the surface property that gives rise to it. A more general description therefore requires the following three elements: (1) the conditional distribution describing how the surface property influences the solvent response, (2) the information about the surface property intrinsically contained in the solvent response, and (3) the inference of the surface property from an observed solvent configuration. Previously, we demonstrated that surface charge density could be inferred from the orientational distribution of interfacial water using information-theoretic analysis and deep learning[4], but these three elements were not explicitly integrated within a single probabilistic formulation.

Here, we formulate the inference of a surface property from interfacial solvation as a probabilistic information transmission problem and as a Bayesian inverse problem. This formulation allows us to distinguish between two questions that are often conflated: how much information about the surface property is contained in the solvent response, and how reliably the surface state can be inferred from that response. Information theory addresses the former independently of any prediction algorithm, and Bayesian inference provides a natural means for the latter. In this way, the focus shifts from the practical question of how accurately a particular model can predict a surface property to the more fundamental question of how reliably information about a surface property is transmitted through the interfacial solvent. It also provides a quantitative route for comparing how different solvents and surface states influence the information transfer.

In this work, we develop and test an information-theoretic framework for inferring the sign of surface charge from interfacial solvent orientation, treating interfacial solvation as an information channel. We consider a minimal model system consisting of positively and negatively charged graphene surfaces in contact with six solvents: water ($H_2O$), acetonitrile (MeCN), methanol (MeOH), ethanol (EtOH), 1-propanol (PrOH), and dimethyl sulfoxide (DMSO). For each solvent, we first characterize the conditional orientational response of the interfacial molecules to the surface charge state. We then coarse-grain the molecular orientation into a binary up/down variable and represent the resulting surface-to-solvent mapping as a binary asymmetric channel (BAC). This representation enables us to quantify the information carried by individual solvent orientations, the information preserved after binary coarse-graining, and the reliability with which the underlying surface charge sign can be recovered from collective solvent observations using Bayesian decoding. By comparing these quantities, we determine how the transmission and recoverability of the surface state information depend on both solvent identity and the strength of the surface perturbation. Our framework provides a quantitative basis for evaluating interfacial solvent orientation as an indirect readout of surface charge sign, which may ultimately enhance the theoretical foundation for indirect surface characterization and noninvasive sensing.

# 2. THEORY

## 2.1 Mapping the Inverse Problem onto a Communication Model

We begin by mapping the inverse problem in statistical inference onto the basic elements of the Shannon-Weaver communication model[25] in information theory. We picture how interfacial solvent responds to the presence of a surface as a physical communication since the physicochemical properties of the surface affect the behavior of the surrounding solvent in such a way that can carry unique information about a certain surface property to an observer.

For the simplest case considered here, the unknown surface property is the sign of a uniform surface charge. For a configuration containing $N$ solvent molecules in the selected interfacial region, the complete information pathway can be represented as

$$S \xrightarrow{\epsilon} X^N \xrightarrow{W} Y^N \xrightarrow{\delta} \hat{S}. \tag{1}$$

Here, $S \in \{-,+\}$ is the surface charge sign and serves as the original message. Let $\mathbb{F}_2 = \{0,1\}$ denote the binary field used as the code alphabet. The idealized physical encoder $\epsilon: \{-,+\} \rightarrow \mathcal{C}$ maps the two charge signs to the two codewords of the codebook $\mathcal{C} = \{0^N, 1^N\} \subseteq \mathbb{F}_2^N$, which is a binary repetition code. The encoded message $X^N = \epsilon(S) = (X_1, \ldots, X_N) \in \mathcal{C}$ is the ideal binary solvent orientation codeword. The combined effects of thermal fluctuations and intermolecular, ionic, and surface interactions are represented by noise $\xi$. In the binary representation, these perturbations may appear as bit flips. The channel $W$ describes the resulting probabilistic transformation of the ideal codeword $X^N$ into the observed binary solvent orientation word $Y^N = (Y_1, \ldots, Y_N) \in \mathbb{F}_2^N$. Finally, $\delta: \mathbb{F}_2^N \rightarrow \{-,+\}$ is the decoder, and $\hat{S} = \delta(Y^N) \in \{-,+\}$ is the predicted surface charge sign. The correspondence between the communication model and the interfacial system is summarized in Table 1 and illustrated in Figure 1.

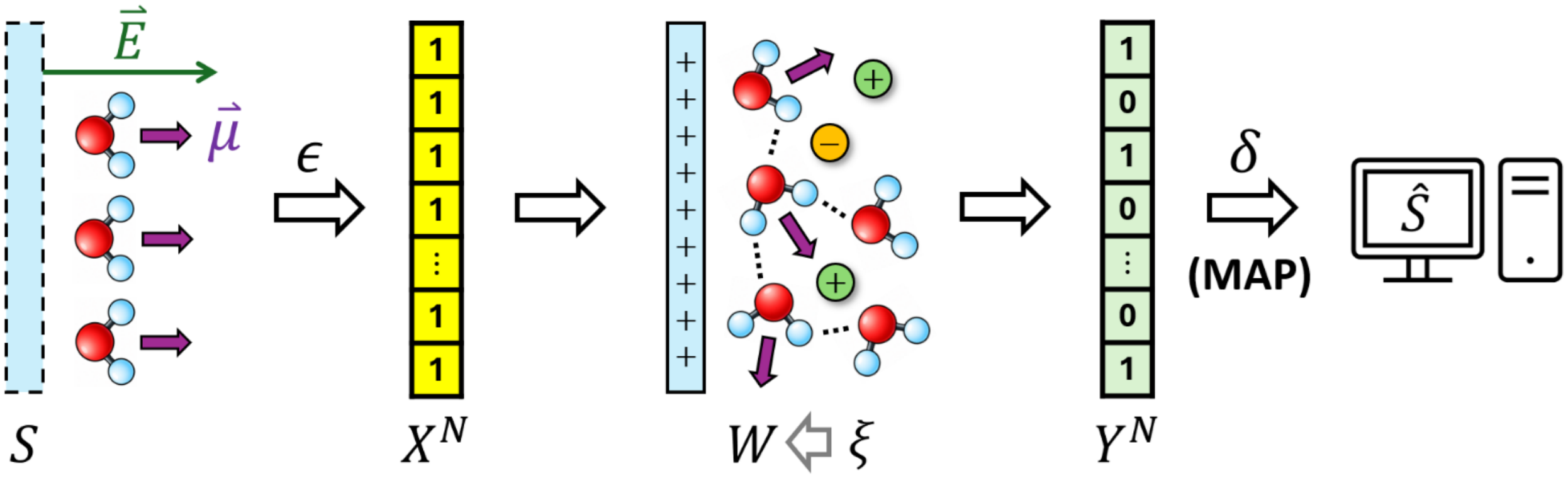

**Figure 1.** Schematic representation of interfacial solvation as an information channel. The surface charge sign $(S)$ serves as the original message and is mapped by the idealized solvent response (induced by the electric field $\vec{E}$) to an ideal binary solvent orientation codeword $(X^N)$. Thermal fluctuations and intermolecular, ionic, and surface interactions are treated collectively as channel noise ($\xi$), producing the observed binary solvent orientation word $(Y^N)$. A maximum a posteriori (MAP) decoder $(\delta)$ then infers the underlying surface charge sign $(\hat{S})$ from the observed solvent orientations.

Table 1. Correspondence between the communication model and the interfacial system.

| Communication component | Mathematical representation | Physical interpretation |
| --- | --- | --- |
| Original message | $S \in \{-, +\}$ | Surface charge sign |
| Sender | Charged surface | Physical object whose state perturbs the solvent |
| Alphabet | $\mathbb{F}_2 = \{0, 1\}$ | Two coarse-grained orientation labels |
| Encoder | $\epsilon: \{-, +\} \rightarrow \mathcal{C}$ | Ideal electric field-solvent response |
| Codebook | $\mathcal{C} = \{0^N, 1^N\}$ | Two ideal orientation patterns |
| Encoded message | $X^N \in \mathcal{C}$ | Ideal binary solvent orientation codeword |
| Channel | $W$ | Interfacial solvation environment |
| Noise | $\xi$ | Combined effects of thermal fluctuations and intermolecular, ionic, and surface interactions that disrupt the ideal orientation |
| Received message | $Y^N \in \mathbb{F}_2^N$ | Observed binary solvent orientation word |
| Decoder | $\delta: \mathbb{F}_2^N \rightarrow \{-, +\}$ | Statistical inference rule |
| Recovered message | $\hat{S} \in \{-, +\}$ | Predicted surface charge sign |
| Receiver | Researcher | Observer who interprets the interfacial solvent structure |

## 2.2 Binary Representation of Interfacial Solvent Orientation

Let the original message be the surface charge sign $S \in \{-,+\}$. The positively and negatively charged surfaces correspond to $S = +$ and $S = -$, respectively. The electrically neutral case is excluded in this formulation. The charged surface acts as the sender because its charge state generates the electric field that perturbs the interfacial solvent structure. The researcher acts as the receiver because the ultimate objective is to infer $S$ from the solvent structure observed at the interface. For clarity, we assume that the model surface is flat, chemically homogeneous, and uniformly charged. These restrictions allow us to focus solely on the relationship between charge sign and solvent orientation before additional sources of interfacial complexity are introduced.

The charged surface generates an electric field along the surface normal. The electric field interacts with molecular charges and dipoles, leading to orientational polarization of the solvent. We model the ideal response of the solvent induced by the electric field as a physical encoder $\epsilon: \{-,+\} \rightarrow \mathcal{C}$ where the codebook $\mathcal{C} = \{0^N, 1^N\}$ is a binary repetition code. Let $\boldsymbol{\mu}_i$ denote the dipole moment of solvent molecule $i$, and let $\hat{\boldsymbol{n}}$ be the unit vector of the surface normal. The molecular orientation is coarse-grained into a binary variable using the map

$$b(\boldsymbol{\mu}_i) = \begin{cases} 1, & \boldsymbol{\mu}_i \cdot \hat{\boldsymbol{n}} \geq 0, \\ 0, & \boldsymbol{\mu}_i \cdot \hat{\boldsymbol{n}} < 0. \end{cases} \tag{2}$$

The choice of which direction is labelled 0 or 1 does not affect the framework if the convention is applied consistently. More generally, a different orientational definition or threshold may be employed when it is more appropriate. In this study, the binary variable $b(\boldsymbol{\mu}_i)$ represents the up (labelled 1) and down (labelled 0) orientations of the solvent molecule with respect to the surface normal. We adopted a binary up/down classification of molecular orientation, consistent with previous experimental and computational studies[12, 26-28].

Let $\boldsymbol{\mu}_i^{\text{ideal}}(S)$ denote the dipole orientation of molecule $i$ in the idealized reference system where only an electric field, corresponding to surface charge sign $S$, exists in the complete absence of noise. The ideal orientation bit $X_i$ is defined by applying the binary orientation map $b$ to this ideal molecular orientation $\boldsymbol{\mu}_i^{\text{ideal}}(S)$:

$$X_i = b\left(\boldsymbol{\mu}_i^{\text{ideal}}(S)\right). \tag{3}$$

In the limit of zero noise (ideal limit), the charge sign determines a unique binary orientation. Since all $N$ noninteracting solvent molecules are exposed to the same electric field, their ideal orientation bits are all identical. Denoting the common orientation bit by $x(S) \in \mathbb{F}_2$, we have

$$X_i = x(S), \qquad i = 1, \ldots, N. \tag{4}$$

The ideal encoded orientation codeword is therefore

$$X^N = \epsilon(S) = (X_1, \ldots, X_N) = \big(x(S), \ldots, x(S)\big). \tag{5}$$

We further assume that the two surface charge signs generate opposite ideal binary orientations, so that $x(+) \neq x(-)$, or more precisely, because $x(S)$ is binary, $x(-) = 1 - x(+)$. Thus, one charge sign is represented by the all-zero codeword and the other by the all-one codeword. Adopting the convention $x(-) = 0$ and $x(+) = 1$, the encoder is explicitly given by

$$\epsilon(-) = 0^N, \qquad \epsilon(+) = 1^N, \tag{6}$$

which yields $\mathcal{C} = \{0^N, 1^N\}$.

## 2.3 Binary Asymmetric Channel and Mutual Information

Real interfacial solvent configurations are different substantially from the ideal ones. Thermal fluctuations, solvent-solvent interactions (*e.g.*, hydrogen bonding), interactions with ions, electrostatic screening, and direct solvent-surface interactions can all oppose or reorganize the ideal orientational preference. The combined effects of these processes are treated as effective channel noise $\xi$. The interfacial solvation environment therefore acts as a probabilistic channel that transforms an ideal orientation bit $X_i$ into an observed orientation bit $Y_i$. Since both variables are binary, the simplest effective model is a BAC, represented by the following transition law:

$$W(y|x) = P(Y = y|X = x), \qquad x, y \in \mathbb{F}_2. \tag{7}$$

The term *asymmetric* is important here. There is no general physical reason for an ideal down orientation to flip upward with the same probability that an ideal up orientation flips downward. There exist many factors (*e.g.*, molecular geometry of the solvent) that can make the two error processes unequal. The evidence of this can be found in Results and Discussion.

Let us define the two error probabilities as $\alpha = P(Y = 1|X = 0)$ and $\beta = P(Y = 0|X = 1)$. In other words, $\alpha$ is the probability that an ideal 0 is observed as 1, and $\beta$ is the probability that an ideal 1 is observed as 0. The BAC transition matrix $\mathbf{W}$ can be then written as

$$\mathbf{W} = \begin{bmatrix} P(Y = 0|X = 0) & P(Y = 1|X = 0) \\ P(Y = 0|X = 1) & P(Y = 1|X = 1) \end{bmatrix} = \begin{pmatrix} 1 - \alpha & \alpha \\ \beta & 1 - \beta \end{pmatrix}. \tag{8}$$

The ideal zero-noise limit corresponds to $\alpha = \beta = 0$, in which case $Y_i = X_i$ with probability one. The error probabilities $\alpha$ and $\beta$ are not known a priori, and the number of molecules in the interfacial region may fluctuate with time. Accordingly, they are estimated from molecular dynamics (MD) trajectories generated separately for the two surface charge signs. Let $\mathcal{T}_0$ be the set of sampled frames for the system whose ideal orientation is $X = 0$, and let $\mathcal{T}_1$ be the corresponding set for the system whose ideal orientation is $X = 1$. At frame $t$, let $H_t$ denote the set of solvent molecules in the selected interfacial region, and let $Y_{t,j}$ denote the observed orientation bit of molecule $j \in H_t$. We estimate the transition probabilities by pooling molecule observations over the sampled frames. Thus, the empirical estimator of $\alpha$ is the fraction of observed orientation bits equal to 1 in the trajectory associated with ideal input 0:

$$\hat{\alpha} = \frac{\sum_{t\in\mathcal{T}_0} \sum_{j\in H_t} Y_{t,j}}{\sum_{t\in\mathcal{T}_0} |H_t|}. \tag{9}$$

Similarly, the empirical estimator of $\beta$ is the fraction of observed orientation bits equal to 0 in the trajectory associated with ideal input 1:

$$\hat{\beta} = \frac{\sum_{t\in\mathcal{T}_1} \sum_{j\in H_t} (1 - Y_{t,j})}{\sum_{t\in\mathcal{T}_1} |H_t|}. \tag{10}$$

The estimated transition matrix $\widehat{\mathbf{W}}$ is therefore

$$\widehat{\mathbf{W}} = \begin{pmatrix} 1 - \hat{\alpha} & \hat{\alpha} \\ \hat{\beta} & 1 - \hat{\beta} \end{pmatrix}. \tag{11}$$

The BAC transition probabilities quantify the two possible orientational reversals, but they do not by themselves specify how much information an observed solvent orientation carries about the surface charge sign. The transmitted information also depends on the prior probability $\pi$ assigned to the two surface charge signs. Let $\pi = P(X = 1) = P(S = +)$ where the second equality follows from the convention that the positive surface is assigned the ideal orientation bit $X = 1$. The corresponding probability of $X = 0$ (or $S = -$) is $1 - \pi$. For the BAC defined by $\alpha$ and $\beta$, the marginal probability of observing $Y = 1$ is

$$r = P(Y = 1) = \alpha + \pi(1 - \alpha - \beta). \tag{12}$$

The mutual information between $X$ and $Y$ is then

$$I(X; Y) = H_b(r) - (1 - \pi)H_b(\alpha) - \pi H_b(\beta), \tag{13}$$

where $H_b$ is defined as the binary entropy function

$$H_b(z) = -z\log_2 z - (1 - z)\log_2(1 - z). \tag{14}$$

The ideal orientation bit $X = x(S)$ is a one-to-one deterministic representation of the binary surface charge sign $S$, and therefore, $I(S; Y) = I(X; Y)$. This equality gives the direct physical meaning of the mutual information in our framework. The quantity $I(S; Y)$ is the expected reduction (measured in bits) in uncertainty about the surface charge sign after observing the binary orientation of one interfacial solvent molecule. Also, it quantifies how strongly the observable orientation distribution differs between the two possible surface charge signs. In addition, $0 \leq I(S;Y) \leq 1$ bit since it is non-negative and cannot exceed $\min\{H(S), H(Y)\}$.

## 2.4 Bayesian Decoding of the Surface Charge State

For an actual interfacial solvent configuration, let $\boldsymbol{\mu}_i^{\text{obs}}$ denote the dipole moment vector of molecule $i$. Its binary orientation is obtained using the map defined above:

$$Y_i = b\left(\boldsymbol{\mu}_i^{\text{obs}}\right). \tag{15}$$

The received word is then

$$Y^N = (Y_1, Y_2, \ldots, Y_N). \tag{16}$$

Unlike the ideal codeword $X^N$, the received word may contain both zeros and ones. For example, a configuration may have $Y^N = (1, 0, 0, 1, 1, \ldots)$, even when the corresponding ideal codeword contains only zeros or only ones. The observed heterogeneity represents the manifestation of the effective channel noise at the molecular scale.

We set up a statistical inference rule for decoding (*i.e.*, recovering the original message from the received word) based on maximum a posteriori (MAP) estimation. For a single observed orientation bit, the posterior probability of a positive surface after observing $Y = 1$ is

$$P(S = +|Y = 1) = \frac{\pi(1 - \beta)}{r}, \tag{17}$$

whereas after observing $Y = 0$, it is

$$P(S = +|Y = 0) = \frac{\pi\beta}{1 - r}. \tag{18}$$

Likewise,

$$
\begin{aligned}
P(S = -|Y = 1) &= \frac{(1 - \pi)\alpha}{r}, \\
P(S = -|Y = 0) &= \frac{(1 - \pi)(1 - \alpha)}{1 - r}.
\end{aligned}
\tag{19}
$$

We now extend the inference from a single orientation bit to the complete received word. For a configuration size $N$, let $y^N = (y_1, \ldots, y_N) \in \mathbb{F}_2^N$ denote the realization of $Y^N$. The decoder is a decision function $\delta: \mathbb{F}_2^N \rightarrow \{-, +\}$, with $\hat{S} = \delta(y^N)$. Letting $\pi_+ = \pi$ and $\pi_- = 1 - \pi$, the MAP decoder selects the charge sign with the largest posterior probability:

$$
\hat{S} = \underset{s \in \{+,-\}}{\operatorname{argmax}} \, P(Y^N = y^N \mid S = s)\pi_s. \tag{20}
$$

Solvent orientations may exhibit temporal persistence and spatial correlations arising from intermolecular interactions and collective responses to the interfacial environment. Nevertheless, we treat the observed orientation bits within a configuration as conditionally independent given the charge sign $S$, with common BAC transition probabilities. Under this approximation,

$$
P(Y^N = y^N \mid S = s) = \prod_{i=1}^{N} W\left(y_i \mid x(s)\right). \tag{21}
$$

For the repetition code $\mathcal{C} = \{0^N, 1^N\}$, let

$$
K = d_H(Y^N, 0^N), \tag{22}
$$

which is the Hamming distance between the received word $Y^N$ and the ideal codeword $0^N$. Then we have

$$
N - K = d_H(Y^N, 1^N). \tag{23}
$$

These distances count the observed orientation bits that disagree with each ideal codeword. Therefore, $K$ is the number of observed up orientations, and $N - K$ is the number of observed down orientations. For the independent and identically distributed Bernoulli BAC, the conditional likelihoods are

$$P(Y^N = y^N \mid S = +) = (1 - \beta)^K \beta^{N-K} \tag{24}$$

and

$$P(Y^N = y^N \mid S = -) = \alpha^K (1 - \alpha)^{N-K}. \tag{25}$$

The log posterior odds are therefore

$$\Lambda(y^N) = \log \frac{P(S = + | Y^N = y^N)}{P(S = - | Y^N = y^N)} = K \log \frac{1 - \beta}{\alpha} + (N - K) \log \frac{\beta}{1 - \alpha} + \log \frac{\pi}{1 - \pi}. \tag{26}$$

In this study, we assume equal priors, $\pi = 0.5$. The resulting decision rule is

$$\hat{S} = \begin{cases} +, & \Lambda(y^N) \geq 0, \\ -, & \Lambda(y^N) < 0. \end{cases} \tag{27}$$

# 3. COMPUTATIONAL METHODS

The model surface was created from a graphene sheet with lateral dimensions of $11.0 \times 11.0$ $nm^2$. A net surface charge was distributed uniformly over all the constituent atoms to construct an idealized planar surface with a spatially uniform charge density. We selected graphene as the model surface because, in addition to its simple structure and planar geometry for theoretical development, it is consistent with our previous work[4] and its interface with solvent has been thoroughly probed both experimentally and computationally. The net surface charge $Q$ was varied between $-148\ e$ and $148\ e$ so that the surface charge density $\sigma$ varied between $-0.20$ $C/m^2$ and $0.20$ $C/m^2$. Six surface charge densities were considered in this study: $\sigma = \pm 0.05$ $C/m^2$, $\pm 0.10$ $C/m^2$, and $\pm 0.20$ $C/m^2$, corresponding to $Q = \pm 37\ e$, $\pm 74\ e$, and $\pm 148\ e$, respectively.

For each surface charge density, the graphene sheet was solvated with one of the following six solvents: water ($H_2O$), acetonitrile (MeCN), methanol (MeOH), ethanol (EtOH), 1-propanol (PrOH), and dimethyl sulfoxide (DMSO). The initial box dimensions were $11.0 \times 11.0 \times 11.0$ $nm^3$. Each system was then neutralized with $Na^+$ and $Cl^-$ ions, and additional ions were added to obtain a NaCl concentration of 150 mM. Each system contained approximately 83,000 to 125,000 atoms in total, including all explicit hydrogen atoms.

All-atom MD simulations were performed using NAMD[29] (version 2.14) and the CHARMM36m force field[30]. Water molecules were modeled using the TIP3P water model[31], and the other solvent molecules, graphene carbons, and ion parameters[32] were taken from the CHARMM force field[30,33]. Each system was first subjected to 1,000 steps of energy minimization. Atomic velocities were then reinitialized from a random distribution at 300 K, after which the system was equilibrated for 2 ns in the NVT ensemble and subsequently for 2 ns in the NPT ensemble at 300 K and 1 atm. Temperature was controlled using Langevin dynamics[34] with a damping coefficient of 1 $ps^{-1}$, and pressure was controlled using the modified Nosé-Hoover Langevin piston method[35-36]. Covalent bonds involving hydrogen atoms were constrained using the ShakeH algorithm[37]. The carbon atoms in the graphene sheet were fixed in location. Long-range electrostatic interactions were treated with the particle mesh Ewald[38-39] method, and van der Waals interactions were truncated using a 12 Å cutoff. The equations of motion were integrated using a velocity-Verlet algorithm with a time step of 2 fs. A 100 ns production trajectory was generated for each of the 36 solvent-surface charge combinations, yielding a total production simulation time of 3.6 $\mu$s. MD trajectories were visualized and analyzed using VMD[40] (version 1.9.3). All data processing and analysis scripts were written in-house using Tcl and Julia. Representative simulation input files and analysis scripts used for the water system are publicly available at https://github.com/MyonginOhLab/interfacial-solvation-information-channel/.

# 4. RESULTS AND DISCUSSION

## 4.1 Surface Charge-Dependent Orientational Response

We first defined the interfacial layer for each solvent and surface charge density. To this end, we computed the number density of a representative atom, chosen as the atom closest to the center of mass of the solvent molecule, as a function of the perpendicular distance from the surface. We then identified the density minimum separating the first interfacial layer from the subsequent solvent layers and used this position as the outer boundary of the interfacial region. When the first interfacial layer contained multiple subpeaks, the minimum beyond the entire first layer was selected rather than a local minimum between the subpeaks. The complete number density profiles and the interfacial cutoffs are presented in Figures S1-S6 and Table S1, respectively, in the Supporting Information.

We then computed the orientational distribution of the interfacial solvent molecules for each solvent and surface charge density. For each solvent molecule, the dipole moment vector $\boldsymbol{\mu}$ was calculated from the atomic partial charges and positions as

$$\boldsymbol{\mu} = \sum_i q_i(\boldsymbol{r}_i - \boldsymbol{r}_0), \tag{28}$$

where $q_i$ and $\boldsymbol{r}_i$ are the partial charge and position vector of atom $i$, respectively, and $\boldsymbol{r}_0$ is an arbitrary reference origin. Since each solvent molecule is electrically neutral, the calculation of $\boldsymbol{\mu}$ is independent of the choice of $\boldsymbol{r}_0$, and $\boldsymbol{\mu}$ points from the centroid of negative charge towards the centroid of positive charge. The molecular orientation $\Theta$ relative to the surface was defined as

$$\Theta = \cos\theta = \frac{\boldsymbol{\mu} \cdot \hat{\boldsymbol{n}}}{\|\boldsymbol{\mu}\|}, \tag{29}$$

where $\hat{\boldsymbol{n}}$ is the surface normal vector pointing from the surface into the solvent phase. Accordingly, $\Theta = 1$ corresponds to the molecular dipole aligned with the surface normal, whereas $\Theta = -1$ indicates the opposite orientation.

The orientational response of the interfacial solvent was quantified by the conditional probability distribution $P(\Theta|S)$, where the surface states $S = +$ and $S = -$ denote positively and negatively charged surfaces, respectively. For each $S$, the range of $\Theta$ from −1 to 1 was divided into 40 equally spaced bins with a bin width of 0.05. The resulting histogram was normalized such that the probabilities over all 40 bins summed to unity. Figure 2 shows $P(\Theta|S)$ for the six solvents at surface charge density magnitude $|\sigma| = 0.10$ $C/m^2$. The corresponding distributions for $|\sigma| = 0.05$ $C/m^2$ and $|\sigma| = 0.20$ $C/m^2$ can be found in Figures S7 and S8, respectively, in the Supporting Information.

In all cases, the orientational distributions depend strongly on the sign of surface charge, implying that the interfacial solvent retains information about the underlying surface state $S$. Importantly, the response is generally asymmetric with respect to charge reversal, such that $P(\Theta|S = +)$ is not simply the mirror image of $P(\Theta|S = -)$, *i.e.*, $P(\Theta|S = +) \neq P(-\Theta|S = -)$. This asymmetry reflects the complex nature of the noise arising from solvent-ion-surface interactions and thermal fluctuations. Such asymmetry motivates our subsequent representation of the surface-to-solvent communication process as a BAC model.

The shape and magnitude of the orientational response also vary significantly among solvents. For example, $H_2O$, MeOH, and EtOH exhibit relatively broad distributions, whereas MeCN and DMSO show sharper peaks. MeCN and PrOH additionally exhibit multimodal distributions. These differences indicate that solvent identity affects not only the preferred orientation of the interfacial molecules but also the statistical structure of the orientational response. Most importantly, although the positive and negative surface states generate distinguishable orientational distributions, their visual separation does not by itself indicate which solvent carries the greatest amount of information about the sign of the surface charge. Information content must instead be quantified from the conditional distributions, which we examine below using mutual information and decoding performance.

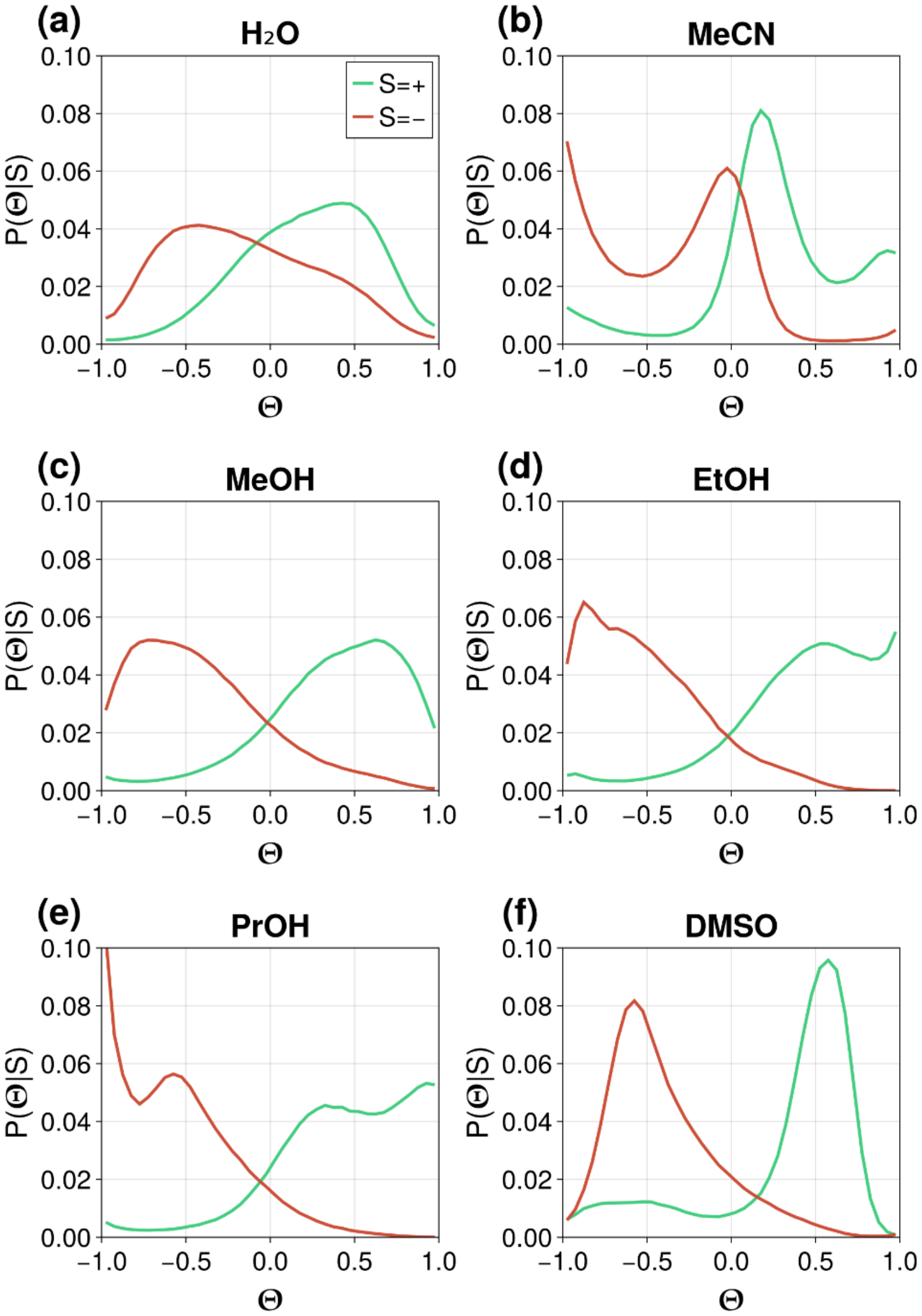

**Figure 2.** Normalized conditional orientational probability distributions $P(\Theta|S)$ of interfacial solvent molecules at positively ($S = +$, colored in green) and negatively ($S = -$, colored in red) charged graphene surfaces with $|\sigma| = 0.10$ $C/m^2$: (a) $H_2O$, (b) MeCN, (c) MeOH, (d) EtOH, (e) PrOH, and (f) DMSO.

## 4.2 Binary Asymmetric Channel Characteristics

We next coarse-grained the orientational variable $\Theta$ into a binary output variable $Y$, with $Y = 1$ (up) for $\Theta \geq 0$ and $Y = 0$ (down) for $\Theta < 0$. The surface charge sign $S$ can be represented by a binary input variable $X$, with $X = 1$ (up) for a positively charged surface and $X = 0$ (down) for a negatively charged surface due to the deterministic one-to-one mapping scheme between $S$ and $X$. Therefore, we can now define a binary-input, binary-output communication channel. We characterized this channel as a BAC using two conditional error probabilities: $\alpha = P(Y = 1|X = 0)$, the probability of observing an up-oriented solvent molecule at a negatively charged surface, and $\beta = P(Y = 0|X = 1)$, the probability of observing a down-oriented solvent molecule at a positively charged surface. Thus, $1 - \alpha$ and $1 - \beta$ represent the corresponding probabilities of observing the expected orientation for the negative and positive surface states, respectively. Since $\alpha$ and $\beta$ are generally unequal, the BAC accounts for the asymmetric orientational response of the solvent to opposite surface charge signs. The BAC transition matrices estimated from our MD simulations for each solvent and $|\sigma|$ are visualized in Figure 3.

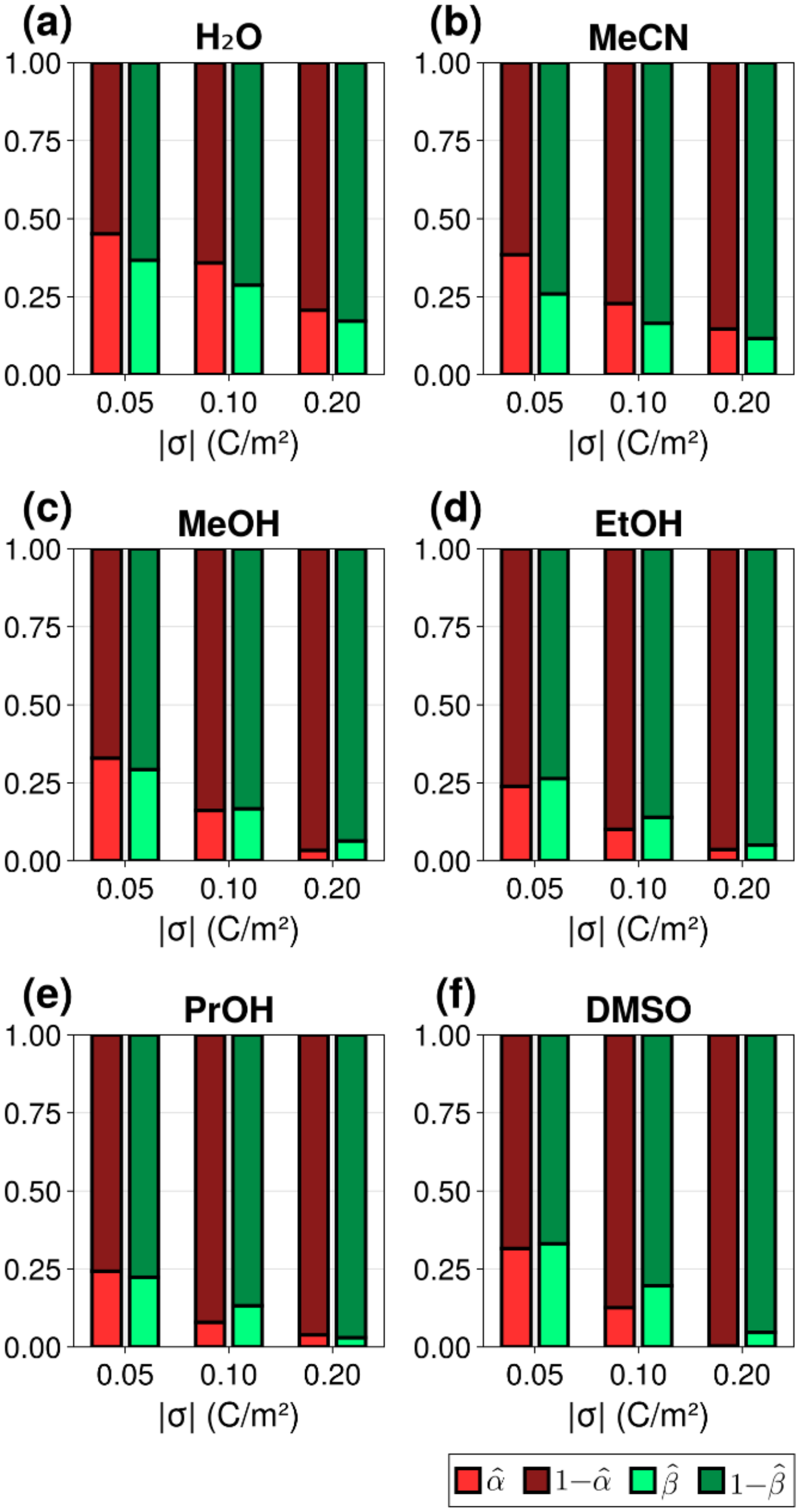

**Figure 3.** BAC transition probabilities estimated from the MD trajectories at $|\sigma| = 0.05, 0.10,$ and $0.20$ C/m$^2$ for (a) $H_2O$, (b) MeCN, (c) MeOH, (d) EtOH, (e) PrOH, and (f) DMSO. Here, $\hat{\alpha}$ (colored in light red) is the error probability at a negatively charged surface, and $\hat{\beta}$ (colored in light green) is the error probability at a positively charged surface. $1 - \hat{\alpha}$ (colored in dark red) and $1 - \hat{\beta}$ (colored in dark green) are the corresponding probabilities of observing the correct orientation.

For all solvents, we observe that both error probabilities, $\hat{\alpha}$ and $\hat{\beta}$, generally decrease with increasing $|\sigma|$, while the corresponding correct orientation probabilities, $1 - \hat{\alpha}$ and $1 - \hat{\beta}$, increase. In other words, increasing $|\sigma|$ progressively biases the interfacial solvent orientation towards the state associated with the underlying charge sign, thereby reducing ambiguity in the binary orientational response. The magnitude of this effect is also solvent-dependent. $H_2O$ and MeCN show appreciable error probabilities even at $|\sigma| = 0.20$ $C/m^2$ ($\hat{\alpha} = 0.206$ and $\hat{\beta} = 0.172$ for $H_2O$; $\hat{\alpha} = 0.147$ and $\hat{\beta} = 0.117$ for MeCN), whereas the error probabilities for MeOH, EtOH, PrOH, and DMSO decrease to approximately 0.06 or even below at the same $|\sigma|$. DMSO displays a particularly strong response, with $\hat{\alpha}$ and $\hat{\beta}$ decreasing to 0.003 and 0.047, respectively, at $|\sigma| = 0.20$ $C/m^2$. Importantly, $\hat{\alpha}$ and $\hat{\beta}$ are generally unequal, and neither error probability is consistently larger than the other across all solvents and $|\sigma|$ with both $\hat{\alpha} > \hat{\beta}$ and $\hat{\alpha} < \hat{\beta}$ observed. The direction and extent of this asymmetry therefore depend on both solvent identity and surface perturbation rather than reflecting a systematic bias towards one charge sign. The implications of these solvent- and charge-dependent transition probabilities for information transmission are quantified below using mutual information.

## 4.3 Solvent-Dependent Information Transmission and Retention

To quantify how much information about the surface charge sign is encoded in the binary solvent orientation, we calculated the mutual information $I(S;Y)$, which is equal to $I(X;Y)$ in our framework, assuming equiprobable positive and negative surface states (*i.e.*, equal priors: $\pi = 0.5$). As shown in Figure 4(a), $I(S;Y)$ increases considerably with $|\sigma|$ for all six solvents, indicating that the binary orientational response becomes increasingly informative as the electrostatic field strengthens. The amount of transmitted information, however, is highly solvent-dependent. At $|\sigma| = 0.05$ $C/m^2$, $I(S;Y)$ ranges from 0.024 bits for $H_2O$ to 0.217 bits for PrOH, whereas at $|\sigma| = 0.20$ C/m$^2$, it ranges from 0.301 bits for $H_2O$ to 0.845 bits for DMSO. The relative ordering also changes with $|\sigma|$: PrOH possesses the largest $I(S;Y)$ at the two lower $|\sigma|$ values, whereas DMSO becomes the most informative at $|\sigma| = 0.20$ C/m$^2$. These results show that the ability of the interfacial solvent to encode surface charge sign information is influenced jointly by solvent identity and $|\sigma|$.

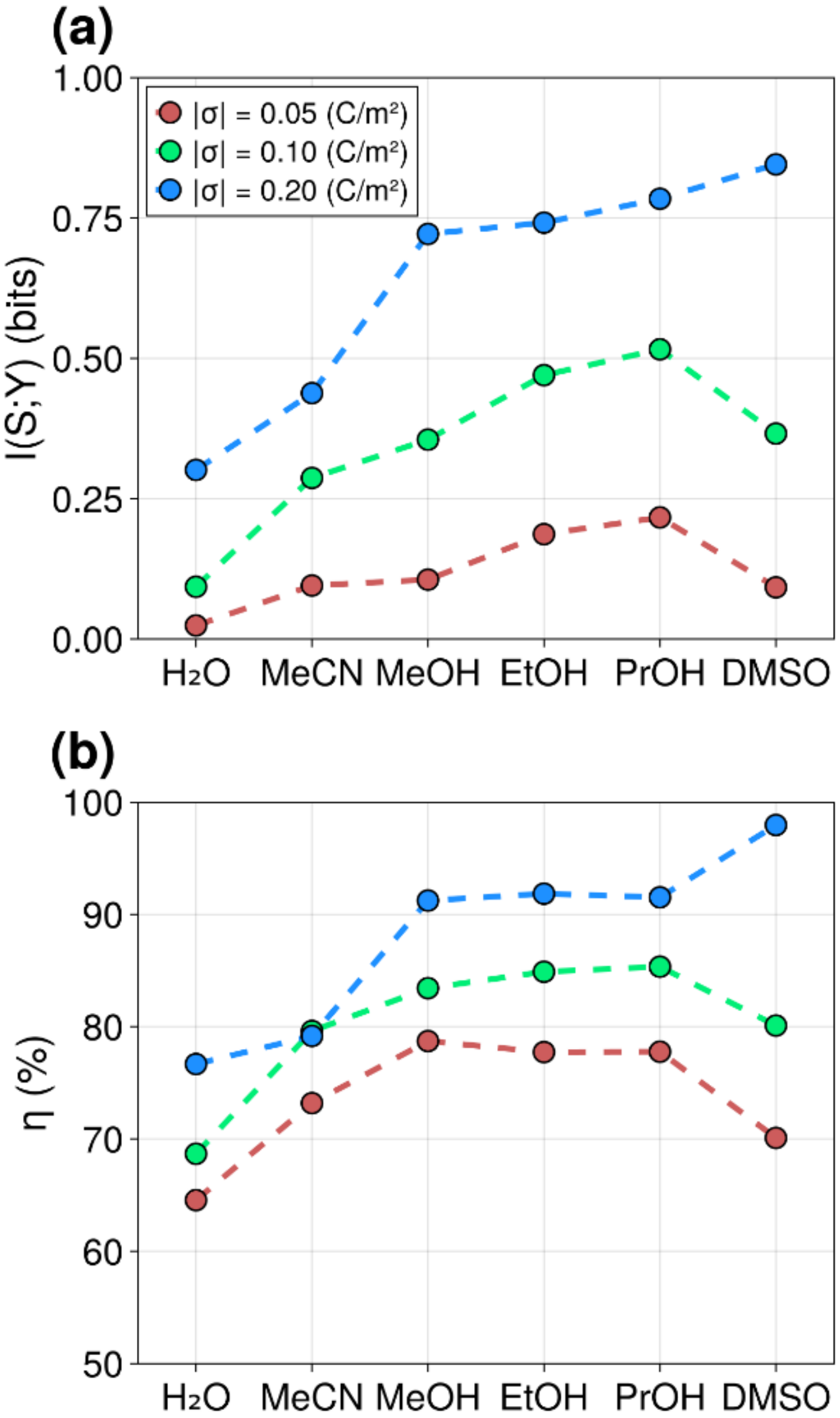

**Figure 4.** (a) Mutual information $I(S;Y)$ between the solvent orientation $Y$ and the surface charge sign $S$, and (b) information retention $\eta$ after coarse-graining into the binary variable for $H_2O$, MeCN, MeOH, EtOH, PrOH, and DMSO at $|\sigma| = 0.05$ (red), $0.10$ (green), and $0.20$ C/m$^2$ (blue).

**Table 2.** Mutual information $I(S;Y)$ and average dipole moment $\langle\mu\rangle$ of interfacial solvent molecules at three surface charge density magnitudes $|\sigma|$. Dipole moments are reported as mean $\pm$ standard deviation.

| | $\lvert\sigma\rvert = 0.05$ $C/m^2$ | | $\lvert\sigma\rvert = 0.10$ $C/m^2$ | | $\lvert\sigma\rvert = 0.20$ $C/m^2$ | |
| --- | --- | --- | --- | --- | --- | --- |
| Solvent | $I(S;Y)$ (bits) | $\langle\mu\rangle$ (D) | $I(S;Y)$ (bits) | $\langle\mu\rangle$ (D) | $I(S;Y)$ (bits) | $\langle\mu\rangle$ (D) |
| $H_2O$ | 0.024 | $2.347 \pm 0.000$ | 0.093 | $2.347 \pm 0.000$ | 0.301 | $2.347 \pm 0.000$ |
| MeCN | 0.095 | $3.793 \pm 0.064$ | 0.287 | $3.794 \pm 0.064$ | 0.438 | $3.794 \pm 0.064$ |
| MeOH | 0.106 | $2.390 \pm 0.127$ | 0.355 | $2.392 \pm 0.126$ | 0.722 | $2.399 \pm 0.126$ |
| EtOH | 0.187 | $2.397 \pm 0.140$ | 0.470 | $2.402 \pm 0.140$ | 0.742 | $2.410 \pm 0.139$ |
| PrOH | 0.217 | $2.396 \pm 0.148$ | 0.516 | $2.400 \pm 0.148$ | 0.784 | $2.417 \pm 0.147$ |
| DMSO | 0.092 | $5.207 \pm 0.139$ | 0.366 | $5.208 \pm 0.139$ | 0.845 | $5.214 \pm 0.139$ |

To examine whether the dependence of mutual information on solvent identity can be explained by molecular dipoles, we compared $I(S;Y)$ with the average dipole moments $\langle\mu\rangle$ of the interfacial solvent molecules (Table 2). No simple relationship is observed. For example, DMSO has by far the largest dipole moment ($\sim 5.21$ D), but at $|\sigma| = 0.05$ $C/m^2$, its mutual information (0.092 bits) is lower than those of the alcohols. Conversely, MeOH, EtOH, and PrOH have nearly identical dipole moment magnitudes ($\sim$2.39-2.42 D), yet their mutual information increases from MeOH to EtOH to PrOH. Furthermore, for each solvent, $\langle\mu\rangle$ changes very little with $|\sigma|$, while $I(S;Y)$ increases markedly. Therefore, dipole moments alone cannot explain the solvent- and charge-dependent information transmission.

Instead, the mutual information is affected by competition among electric field-dipole interactions, solvent-solvent interactions, solvent-surface interactions, ionic screening, and so on. $H_2O$ has the lowest $I(S;Y)$ at all three $|\sigma|$ despite having a dipole moment similar to those of the alcohols. This behavior may be attributed to a strongly cooperative hydrogen bond network that $H_2O$ molecules forge. For instance, previous MD simulations of charged graphene-water interfaces have shown that charge-induced molecular reorientation is accompanied by substantial reorganization of the interfacial hydrogen bonding topology[5]. Interestingly, a clear trend is observed within the alcohol series, for which $I(S;Y)$ increases with the length of the alkyl chain at all three $|\sigma|$ values, in spite of their nearly identical dipole moments. Previous density functional theory calculations with dispersion correction have shown that the alcohol-graphene binding energy increases linearly with alkyl-chain length from methanol to 1-pentanol[41]. The increase in mutual information from MeOH to PrOH is consistent with the reported trend in surface-alkyl dispersion interactions which may contribute to more distinct orientational responses. However, our analysis does not isolate these molecular contributions individually, and a quantitative decomposition of these competing contributions is beyond the scope of the present study. Future work will assess whether structural and physicochemical descriptors can explain and predict solvent-dependent information transmission using interpretable machine learning models.

We also computed the information retained upon coarse-graining of the orientational variable $\Theta$ into the binary variable $Y$ using the information retention $\eta$, which is defined as

$$\eta = \frac{I(S;Y)}{I(S;\Theta)} \times 100\ \%. \tag{30}$$

Here, under the assumption that $\pi = 0.5$, $I(S;\Theta)$ is equal to the Jensen-Shannon divergence[42] $D_{\mathrm{JS}}(P\|Q)$ given by

$$D_{\mathrm{JS}}(P\|Q) = \frac{1}{2}\left[D_{\mathrm{KL}}(P\|M) + D_{\mathrm{KL}}(Q\|M)\right], \tag{31}$$

where $D_{\mathrm{KL}}$ is the Kullback-Leibler divergence[43] given by

$$D_{\mathrm{KL}}(P\|M) = \sum_{i=1}^{40} P_i \log_2\left(\frac{P_i}{M_i}\right) \tag{32}$$

and

$$D_{\mathrm{KL}}(Q \| M) = \sum_{i=1}^{40} Q_i \log_2 \left( \frac{Q_i}{M_i} \right). \tag{33}$$

Here, $P_i$ and $Q_i$ are the probabilities of the $i$th bin in the orientational histograms for the positively and negatively charged surfaces, respectively, and $M_i$ is the average of the two:

$$M_i = \frac{P_i + Q_i}{2}. \tag{34}$$

Because $Y$ is a deterministic coarse-graining of $\Theta$, the data-processing inequality[44] requires $I(S; Y) \leq I(S; \Theta)$. Thus, $\eta$ measures the fraction of the information about the surface charge sign preserved after reducing the orientational variable $\Theta$ to the binary variable $Y$.

We detect that the retained information generally increases with $|\sigma|$, reaching approximately 91-92% for MeOH, EtOH, and PrOH and 98% for DMSO at $|\sigma| = 0.20$ $C/m^2$. Thus, at the largest $|\sigma|$, the binary sign of the solvent orientation alone captures most of the charge sign information carried by the original orientational distribution for these solvents. In contrast, $H_2O$ and MeCN retain only approximately 77% and 79%, respectively, even at the largest $|\sigma|$, indicating that a non-negligible fraction of the charge sign information resides in the original distribution of $\Theta$ that is lost upon binary coarse-graining.

## 4.4 Bayesian Decoding from Collective Solvent Orientations

Finally, we evaluated how reliably the surface charge sign could be inferred from the collective orientations of multiple interfacial solvent molecules. For each trajectory frame and observation size $N$, $N$ interfacial solvent molecules were randomly sampled without replacement, and the number of molecules $K$ with an up orientation ($Y = 1$) was counted. The surface state was then inferred using a MAP decoder as described in the Methods section. For each $N$, the random sampling and decoding procedure was repeated ten times per trajectory frame, and the decoding error probability was calculated as one minus the fraction of correctly decoded observations. This procedure was performed separately for the positively and negatively charged trajectories, yielding the decoding error probabilities $P_e^{(+)}(N)$ and $P_e^{(-)}(N)$, respectively. The overall error probability $P_e(N)$ reported in Figure 5 is their arithmetic mean, namely,

$$P_e(N) = \frac{P_e^{(+)}(N) + P_e^{(-)}(N)}{2}. \tag{35}$$

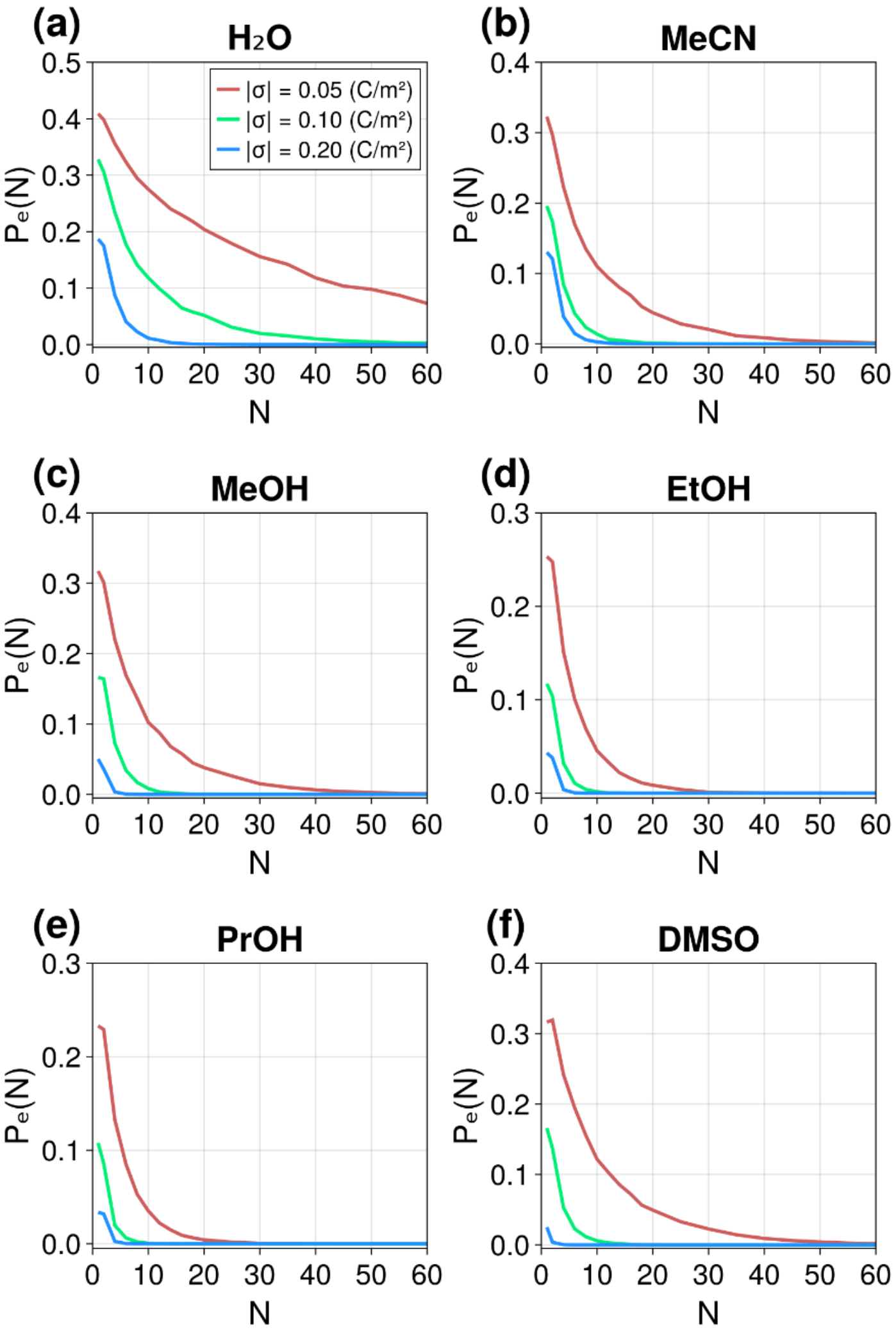

**Figure 5.** Decoding error probability $P_e$ for inferring the surface charge sign from the collective binary orientations of randomly selected $N$ interfacial solvent molecules for (a) $H_2O$, (b) MeCN, (c) MeOH, (d) EtOH, (e) PrOH, and (f) DMSO at $|\sigma| = 0.05$ (red), $0.10$ (green), and $0.20$ $C/m^2$ (blue).

As shown in Figure 5, $P_e(N)$ decreases exponentially with increasing $N$ for all solvents and $|\sigma|$; in other words, observations from multiple interfacial solvent molecules progressively improve inference of the underlying surface charge sign. Intriguingly, the rate at which $P_e(N)$ decreases also depends on both the solvent and $|\sigma|$. At $|\sigma| = 0.05$ C/m$^2$, large differences are observed among the solvents: $P_e < 0.05$ is reached at approximately $N = 10$ for EtOH and PrOH, $N = 18$ for MeOH, and $N = 20$ for MeCN and DMSO, whereas $H_2O$ does not reach this threshold even at $N = 60$. Increasing $|\sigma|$ significantly reduces the number of molecular observations required for reliable inference. At $|\sigma| = 0.10$ C/m$^2$, most organic solvents reach $P_e < 0.05$ with only four to six molecules, while $H_2O$ still requires approximately 25 molecules. At $|\sigma| = 0.20$ C/m$^2$, the same threshold is attained with only a single molecule for the alcohols and DMSO, four molecules for MeCN, and six molecules for $H_2O$. These results show that surface charge sign information is not restricted to the orientation of any individual solvent molecule but is distributed statistically over the interfacial solvent population, such that combining observations from multiple molecules can attenuate the degree of uncertainty in the inference.

# 5. CONCLUSIONS

In this work, we developed an information-theoretic framework for describing how information about a surface state is encoded, transmitted, and recovered through interfacial solvation. Rather than treating interfacial solvent configurations solely as a consequence of a surface perturbation, we considered the inverse problem of whether the underlying surface state can be inferred from the collective response of the solvent molecules. Using the charge sign of a flat surface as a minimal model problem, we represented the relationship between the charged surface and interfacial solvent orientation as a probabilistic communication channel. We then used mutual information to quantify information transmission and Bayesian inference to recover the underlying surface state. This formulation allows us to answer two critical questions: how much information about the surface state is contained in the solvent response, and how reliably that state can be recovered from molecular observations.

Our results show that interfacial solvent orientation carries measurable information about the surface charge sign, but both the amount and the form of this information depend strongly on solvent identity and $|\sigma|$. The orientational response is generally asymmetric with respect to charge reversal, providing a physical basis for representing the coarse-grained up/down response as a BAC. The mutual information increases with $|\sigma|$ for all six solvents examined, although its magnitude and solvent ordering vary substantially. Importantly, molecular dipole moments alone do not explain these differences. This indicates clearly that information transmission emerges from the combined effects of many factors, including electric field-dipole interactions, solvent-solvent interactions, solvent-surface interactions, and ionic screening. Within the alcohol series, for example, mutual information increases from MeOH to EtOH to PrOH despite their nearly identical dipole moments, suggesting that differences in solvent-surface interactions may contribute to the solvent-dependent information transmission.

We further showed that a large fraction of information can survive a severe coarse-graining of molecular orientation. At the largest $|\sigma|$, for instance, the binary up/down representation preserves approximately 91-92% of the orientational information for MeOH, EtOH, and PrOH and approximately 98% for DMSO, whereas $H_2O$ and MeCN retain approximately 77% and 79%, respectively. Thus, for several solvents, the sign of the molecular orientation alone captures most of the surface state information present in the original orientational distribution at high charge densities. Bayesian decoding further demonstrates that this information can be recovered collectively; that is, combining observations from multiple interfacial molecules progressively diminishes the decoding error. The number of observations required for reliable inference depends jointly on solvent identity and the strength of the surface perturbation.

In summary, our results reveal that the interfacial solvent layer can serve as a collective statistical readout of the hidden surface state. The present study deliberately considers a simple system consisting of flat, chemically homogeneous graphene surfaces, a binary surface charge state, and a binary orientational observable. The Bayesian decoder also employs an independent and identically distributed Bernoulli approximation to the BAC for tractability. These simplifications enable us to define the information pathway and quantify information transmission explicitly, but they are not fundamental requirements of the framework proposed in this study. The same framework can, in principle, be extended to other surface properties and solvent responses, chemically heterogeneous interfaces, and more general probabilistic channel and inference models. Future work will also investigate whether structural and physicochemical descriptors can explain and predict solvent-dependent information transmission using interpretable machine learning approaches.

# AUTHOR INFORMATION

## Corresponding Author

Myongin Oh
Department of Chemistry
Faculty of Science
Memorial University of Newfoundland
45 Arctic Ave, St. John's, NL, Canada A1C 5S7
Email: myongino@mun.ca
Phone: +1 709-864-8650

## Author Contributions

The manuscript was written through contributions of all authors. M.O. conceived and designed the study, developed the mathematical framework, performed the molecular dynamics simulations and analyses, interpreted the results, and wrote the original draft. C.O. contributed to the mathematical formulation and manuscript preparation. Both authors discussed the results, revised the manuscript, and approved the final version.

## Notes

The authors declare no competing financial interest.

# ASSOCIATED CONTENT

The Supporting Information is available free of charge.

- Interfacial cutoff distances defining the first solvent layer; number density profiles for the six solvents at six surface charge densities; normalized conditional orientational probability distributions at $|\sigma| = 0.05$ and $0.20$ $C/m^2$ (PDF).

# ACKNOWLEDGMENT

The authors gratefully acknowledge financial support from Natural Sciences and Engineering Research Council of Canada (Discovery Grant) and Memorial University of Newfoundland. Computational resources were provided by SciNet and the Digital Research Alliance of Canada.

For Table of Contents Only

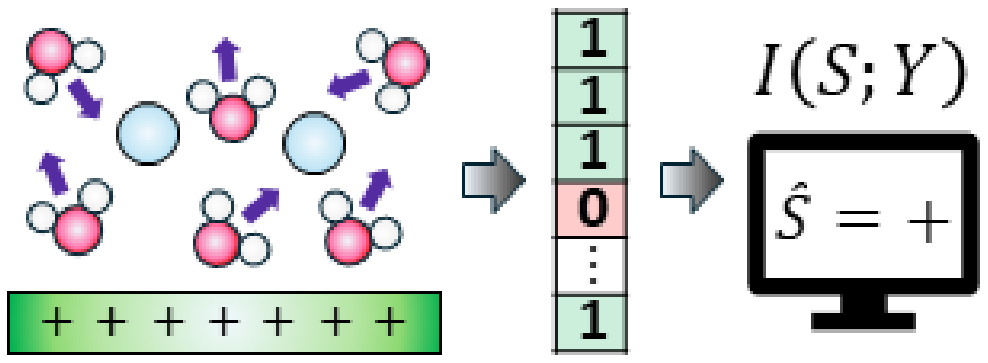

# Supporting Information

*for*

# Interfacial Solvation as an Information Channel: An Information-Theoretic Framework for Surface State Inference

*Myongin Oh*[1], *Changin Oh*[2]

[1]Department of Chemistry, Faculty of Science, Memorial University of Newfoundland, 45 Arctic Ave, St. John's, NL, Canada A1C 5S7

[2]Department of Mathematics, Faculty of Science, Toronto Metropolitan University, 350 Victoria St, Toronto, ON, Canada M5B 2K3

**Table S1.** Interfacial cutoff distances (in Å) defining the first solvent layer for the six solvents at six surface charge densities $\sigma$ (in $C/m^2$).

| Solvent \ $\sigma$ | $-0.05$ | $-0.10$ | $-0.20$ | $0.05$ | $0.10$ | $0.20$ |
| --- | --- | --- | --- | --- | --- | --- |
| $H_2O$ | 5.0 | 5.0 | 4.8 | 4.9 | 4.9 | 4.7 |
| MeCN | 5.8 | 5.9 | 5.7 | 5.8 | 5.8 | 5.8 |
| MeOH | 5.6 | 5.7 | 5.5 | 5.5 | 5.4 | 5.2 |
| EtOH | 5.9 | 5.9 | 5.7 | 6.0 | 6.1 | 5.8 |
| PrOH | 6.5 | 6.5 | 5.3 | 6.5 | 6.3 | 5.7 |
| DMSO | 6.2 | 6.1 | 6.0 | 6.2 | 6.2 | 6.3 |

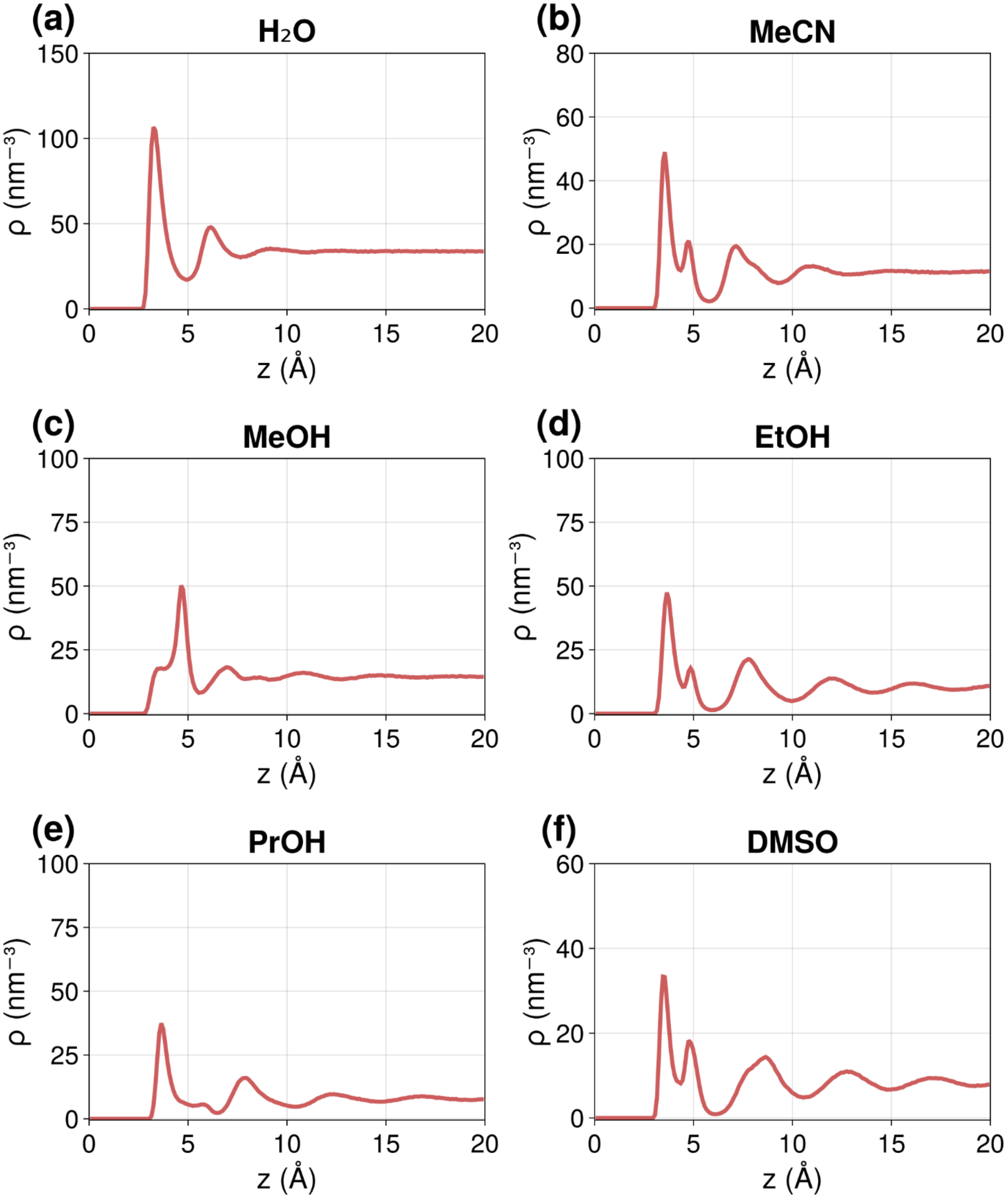

**Figure S1.** Number density profiles $\rho(z)$ for (a) $H_2O$, (b) MeCN, (c) MeOH, (d) EtOH, (e) PrOH, and (f) DMSO at $\sigma = -0.05$ $C/m^2$.

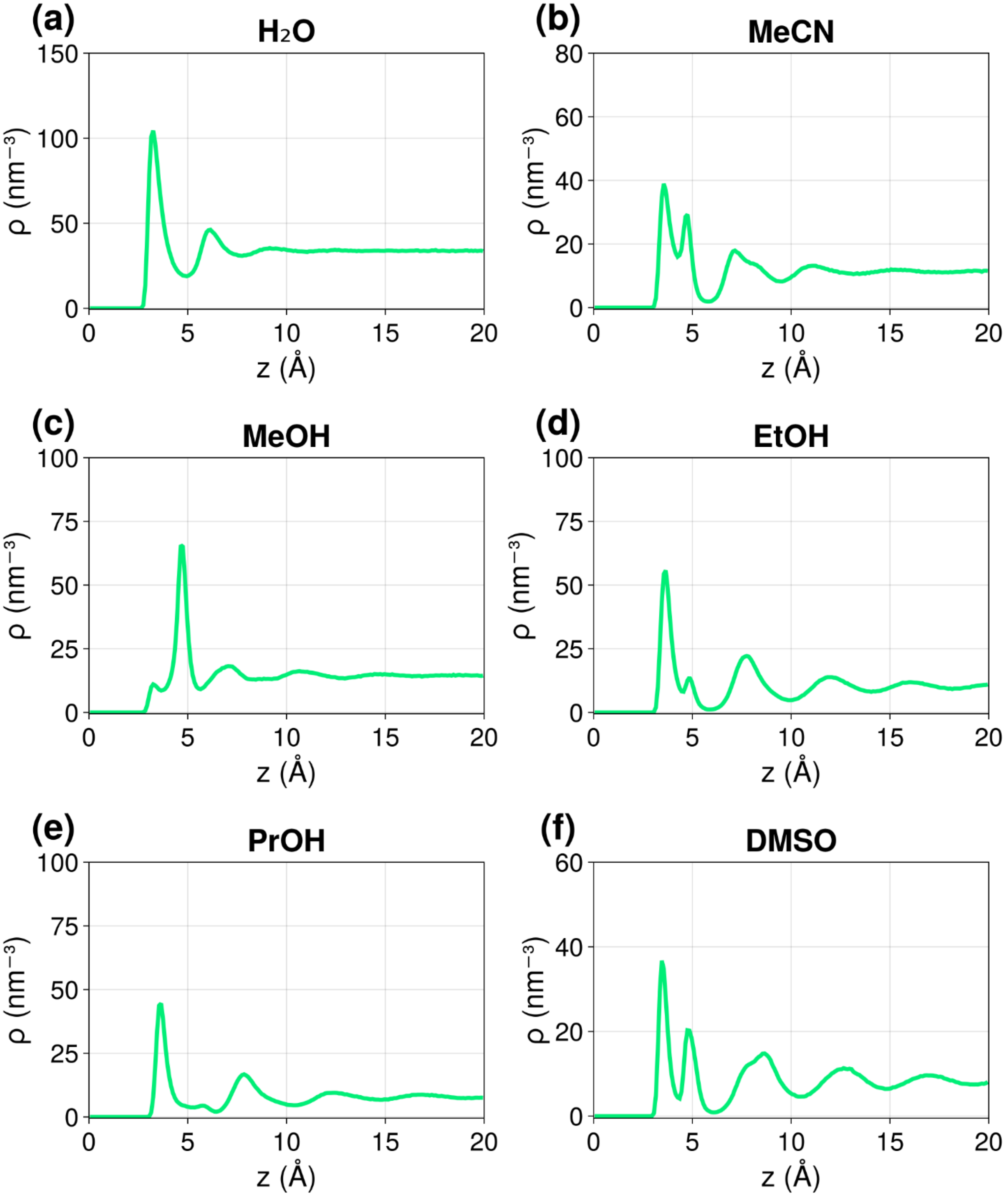

**Figure S2.** Number density profiles $\rho(z)$ for (a) $H_2O$, (b) MeCN, (c) MeOH, (d) EtOH, (e) PrOH, and (f) DMSO at $\sigma = -0.10$ $C/m^2$.

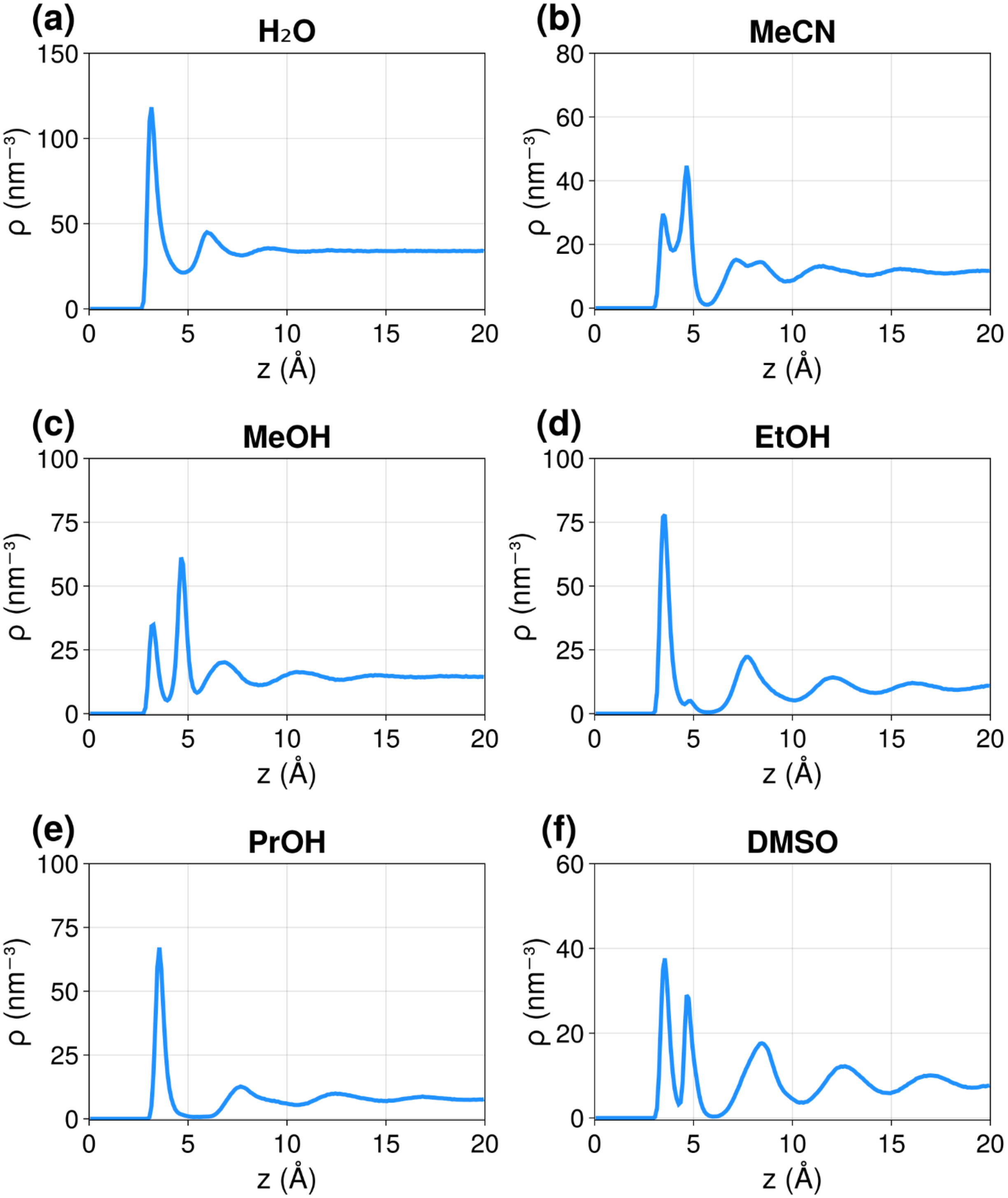

**Figure S3.** Number density profiles $\rho(z)$ for (a) $H_2O$, (b) MeCN, (c) MeOH, (d) EtOH, (e) PrOH, and (f) DMSO at $\sigma = -0.20$ $C/m^2$.

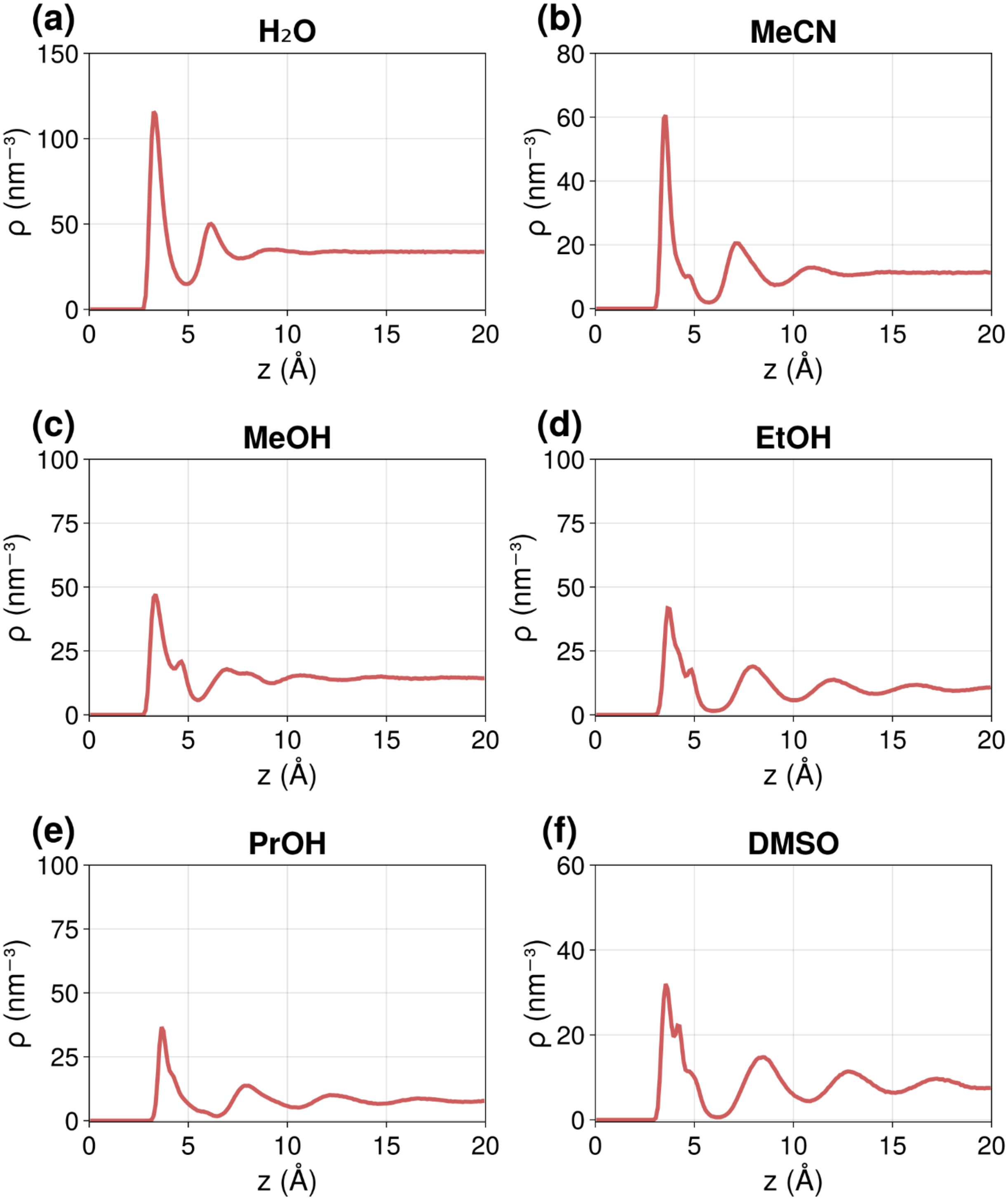

**Figure S4.** Number density profiles $\rho(z)$ for (a) $H_2O$, (b) MeCN, (c) MeOH, (d) EtOH, (e) PrOH, and (f) DMSO at $\sigma = 0.05$ $C/m^2$.

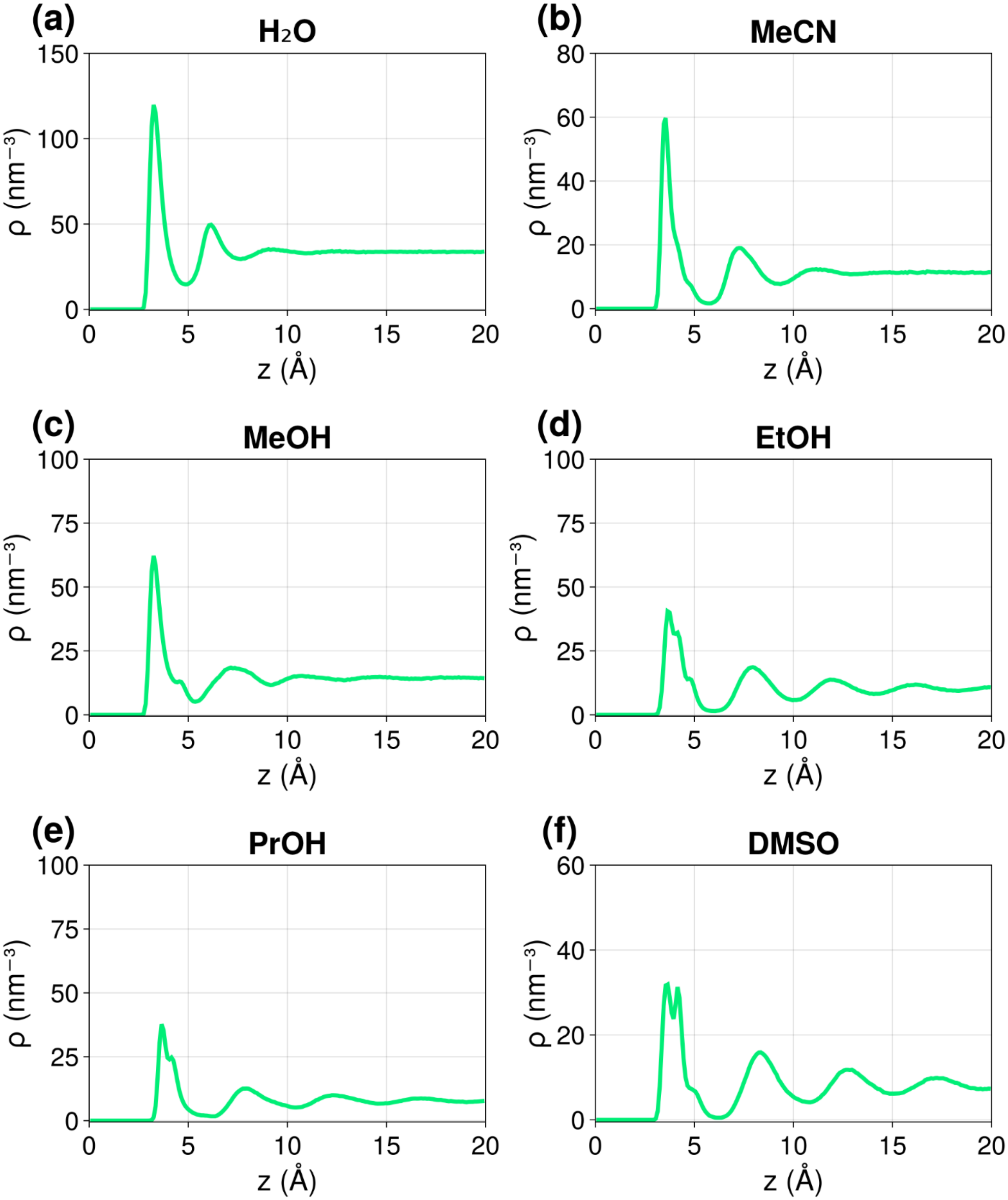

**Figure S5.** Number density profiles $\rho(z)$ for (a) $H_2O$, (b) MeCN, (c) MeOH, (d) EtOH, (e) PrOH, and (f) DMSO at $\sigma = 0.10$ $C/m^2$.

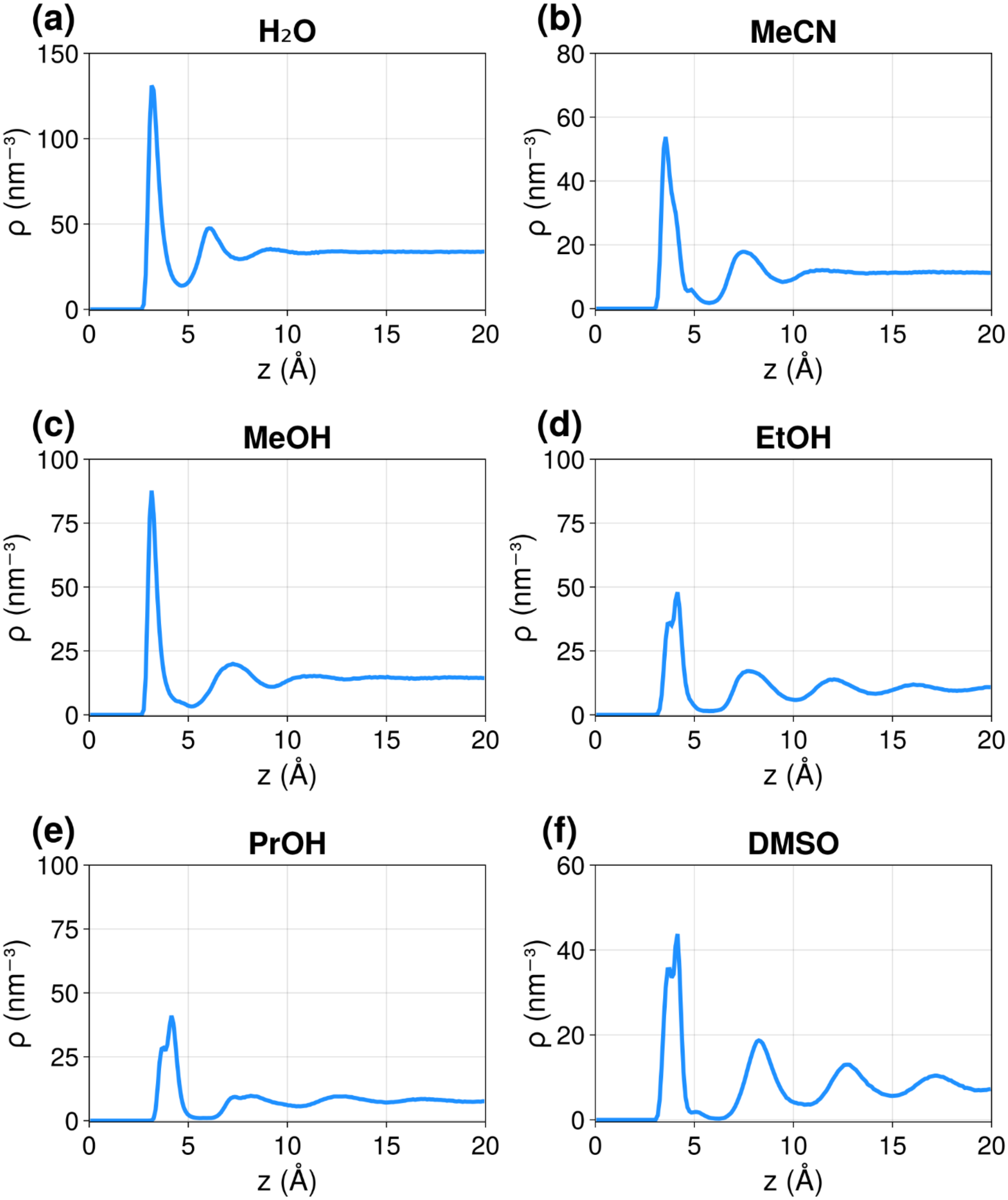

**Figure S6.** Number density profiles $\rho(z)$ for (a) $H_2O$, (b) MeCN, (c) MeOH, (d) EtOH, (e) PrOH, and (f) DMSO at $\sigma = 0.20$ $C/m^2$.

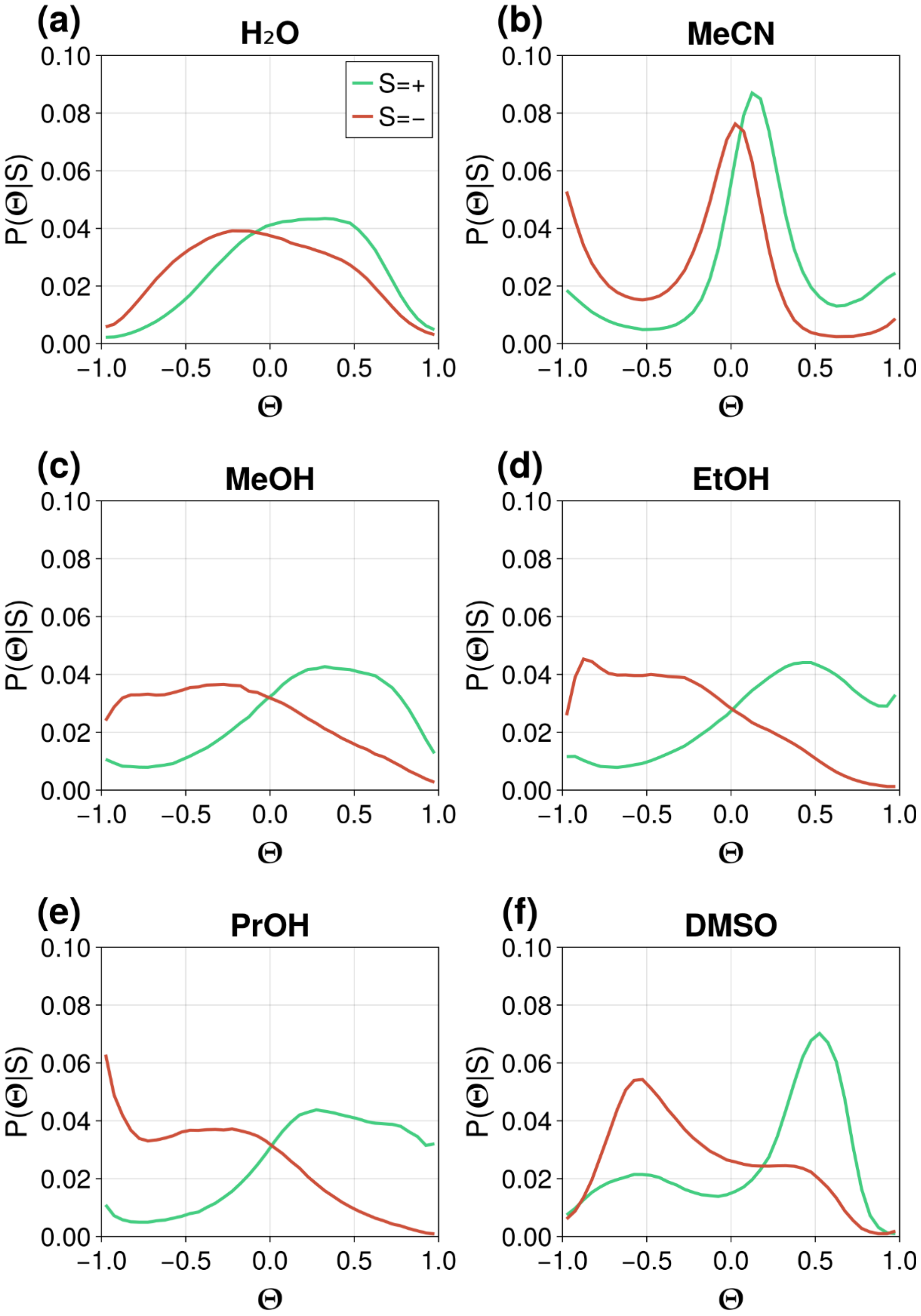

**Figure S7.** Normalized conditional orientational probability distributions $P(\Theta|S)$ of interfacial solvent molecules at positively ($S = +$, colored in green) and negatively ($S = -$, colored in red) charged graphene surfaces with $|\sigma| = 0.05$ $C/m^2$: (a) $H_2O$, (b) MeCN, (c) MeOH, (d) EtOH, (e) PrOH, and (f) DMSO.

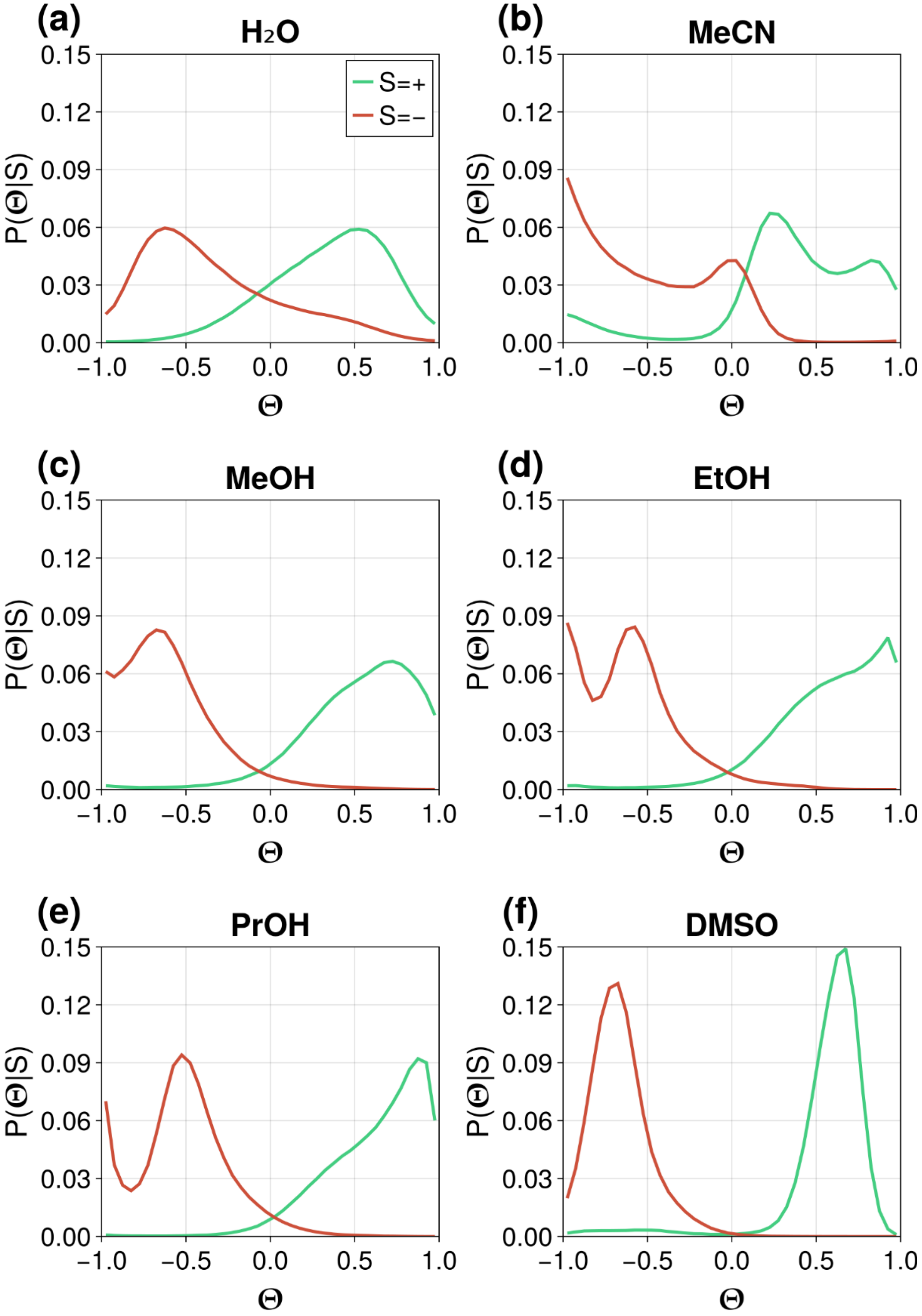

**Figure S8.** Normalized conditional orientational probability distributions $P(\Theta|S)$ of interfacial solvent molecules at positively ($S = +$, colored in green) and negatively ($S = -$, colored in red) charged graphene surfaces with $|\sigma| = 0.20$ C/m$^2$: (a) $H_2O$, (b) MeCN, (c) MeOH, (d) EtOH, (e) PrOH, and (f) DMSO.